\documentclass[11pt,letterpaper]{article}
\usepackage[margin=1in]{geometry}
\usepackage{amsmath,amssymb,amsthm}
\usepackage[numbers,sort&compress]{natbib}
\usepackage{comment}
\usepackage[hidelinks]{hyperref}
\let\articleformattitle\title
\renewcommand{\title}[2][]{\articleformattitle{#2}}
\date{November 23, 2026}
\usepackage{booktabs} 
\usepackage[ruled]{algorithm2e} 
\usepackage{float,placeins}
\usepackage{thm-restate}
\usepackage{thmtools}
\usepackage{multirow}
\usepackage{cleveref}
\usepackage{algpseudocode}
\usepackage{indentfirst}

\usepackage{makecell}

\renewcommand\cite[1]{\citep{#1}}

\usepackage{xcolor}
\newcommand{\Comments}{1}
\newcommand{\mynote}[3]{\ifnum\Comments=1\textcolor{#1}{ #2}#3\fi}

\newif\ifshowauthorcomments
\showauthorcommentsfalse 

\newcommand{\authorcomment}[3]{
  \ifshowauthorcomments
    {\color{#1}\noindent[#2: #3]}
  \fi
}

\newcommand{\citetodo}[1]{\authorcomment{red}{cite}{?}}

\usepackage{booktabs} 
\usepackage{color}
\usepackage{caption}
\usepackage{subcaption}
\usepackage{tabularx}
\usepackage{enumitem}

\usepackage[group-separator={,}]{siunitx}
\usepackage{algorithm2e}

\usepackage{caption}
\SetAlFnt{\small}
\SetAlCapFnt{\small}
\SetAlCapNameFnt{\small}
\SetAlCapHSkip{0pt}
\IncMargin{-\parindent}
\usepackage{multirow}
\usepackage{graphicx}

\setcitestyle{numbers,square}

\title[The Forest from the Trees: Lessons for Public-Sector Deployment from an Academic Collaboration]{The Forest from the Trees: Lessons for Public-Sector Deployment from an Academic Collaboration with NYC Department of Parks and Recreation}

\author{
  Erica Chiang\textsuperscript{1,*}, Katelyn Liu\textsuperscript{1},
  Anum Ahmad\textsuperscript{2}, Gabriel Agostini\textsuperscript{1}, \\ Zhi Liu\textsuperscript{1},
   Tyler Gibson\textsuperscript{3},
  Uma Bhandaram\textsuperscript{3}, and Nikhil Garg\textsuperscript{1,*}\\[0.6em]
  \small \textsuperscript{1} Cornell University\qquad
  \textsuperscript{2} Barnard College\\
  \small \textsuperscript{3} New York City Department of Parks \& Recreation\\[0.4em]
  \small \textsuperscript{*}Corresponding authors:
  \href{mailto:esc99@cornell.edu}{\texttt{esc99@cornell.edu}},
  \href{mailto:ngarg@cornell.edu}{\texttt{ngarg@cornell.edu}}}

\usepackage[explicit]{titlesec}
\titleformat{\paragraph}[runin]
  {\normalfont\normalsize\bfseries}
  {}{0pt}{#1.}

\begin{document}

\maketitle

\begin{abstract}
Recent developments in computational methods, publicly available government administrative data, and willing public agency collaborators have created opportunities for research to improve public-sector decision-making. However, translating technical advances into positive real-world impact introduces many practical, institutional, and collaborative challenges. While these challenges are recognized in existing literature, how they unfold and how researchers navigate them in practice remains under-documented in academic publications. This paper responds to that gap by providing a detailed account of a multi-year academic collaboration with the New York City Department of Parks and Recreation. We center our discussion around two deployment-focused case studies: (1) optimizing street tree planting schedules to prioritize heat-vulnerable areas, and (2) building a service request dashboard to support the agency's performance monitoring and public transparency.

We document how each project evolved, including the stakeholder interactions, decisions we made, iterations, and challenges that shaped each project's development and outcomes. Drawing on these case studies, we then identify four recurring frictions, illustrate how they emerged and how we navigated them in practice, and draw practical lessons from our experiences. By sharing these often-invisible details of both successful and unsuccessful deployment efforts, we aim to support other researchers undertaking similar work. More broadly, we argue that detailed accounts of deployment processes currently constitute ``hidden methods'' in deployment-focused research and should be better documented and incentivized within academia. 
\end{abstract}

\section{Introduction}\label{sec:intro}
Government agencies generate and collect a large volume of data, and recent advances in computational methods offer great promise for leveraging this data to improve public-sector decision-making. In turn, there is much excitement and energy among researchers in the field of ``computation for social good,'' aiming to translate their methodological work into real-world impact.\footnote{{We define computation broadly, across artificial intelligence, predictive and data-driven decision-making, algorithms, matching and mechanism design, optimization, and related fields.}} Examples include applications in
healthcare \cite{bastani2021efficient, chang2021supporting, roth2005kidney, adams2022prospective, jha2026developing, joshi2026reducing, shen2025nowcasting, bartle2025shopping, bartle2025faster}, education \cite{roth2002economist, arteaga2022smart, bertsimas2019optimizing, jeloudar2025optimization},
environmental sustainability \cite{xu2020stay, gholami2017taking}, urban planning \cite{mydlarz_floodnet_2024, zied_abozied_spatial_2025},
food rescue \cite{prendergast2017food, raman2026rescuelens, shi2021recommender}, and social service \cite{chouldechova2018case, ahani2024dynamic}. These projects are often carried out in partnership with governments, nonprofits, and other organizations. 

However, translating technical advances into positive real-world impact remains challenging. A growing literature has emerged on these practical, operational challenges that arise when developing and deploying computational tools \cite{saxena2025ai, paleyes2022challenges, selten2024organizing, majumdar2025hardness, kedron_describing_2025}. 
Recent position papers build on these to argue explicitly that more research needs to study implementation-specific issues for AI in government settings \cite{mergel2024implementing, zuiderwijk2021implications} and to promote academic evaluation norms that better reward substantial practical contributions even in the absence of methodological novelty or quantifiable deployments (such as insights generated from randomized controlled trials) \cite{wilder2025fostering, arribas-bel_urban_2021}.

While this literature identifies many important challenges in deployment-focused work, researchers hoping to undertake similar work often have limited visibility into how these challenges actually unfold in practice or how to navigate them. Details on the iterative, logistic, and on-the-ground steps taken in collaborations are rarely captured in academic publications, which are incentivized to emphasize technical contributions or deployment results rather than the process that produced them. We call these aspects the ``hidden methods'' of a data science project. We argue that documenting these hidden methods, including both successes and failures, can help fill the gap between understanding challenges in principle and knowing how to handle them in practice.

Aiming to fill this gap, we provide a detailed, end-to-end account of a multi-year collaboration with the New York City Department of Parks and Recreation (NYC Parks). We tell the story of our collaboration in the form of two case studies: an optimization model for \textit{scheduling tree planting} to prioritize heat-vulnerable neighborhoods while satisfying operational and policy constraints, and a \textit{service request dashboard} to support both internal agency monitoring and public transparency using open administrative data. NYC Parks plans to use the optimization model for its future tree planting schedule, and the dashboard was ultimately not adopted; we explore these divergent outcomes and what led to each, while arguing that deployment should not be the only metric for evaluating the success of a collaboration. We focus heavily on the evolution of each project, including policy limitations, stakeholder interactions, iterations, and challenges that shaped their development and final outcomes of each---hidden methods that would typically be omitted from an academic paper. 

Drawing on these case studies and our experiences in the multi-year collaboration as a whole, we further reflect on four recurring frictions and practical lessons: (1) \textbf{under-specified agency requirements and goals}, which make it important to use concrete prototypes to elicit tacit domain knowledge and problem requirements---while domain experts deeply understand their context and solution desiderata, they may not be able to directly write them down before seeing candidate solutions; (2) formalizing a computational problem can surface \textbf{competing stakeholder priorities and questions of decision authority} that researchers are not equipped to resolve independently; (3) \textbf{data interoperability and access} can become large bottlenecks throughout development, often requiring teams to find temporary workarounds to maintain progress aligned with their timelines or shaping what a tool can ultimately accomplish; and (4) \textbf{agency priorities, structures, and personnel can change} during or after a collaboration, creating uncertainty around adoption and maintenance, so it is important for a research team to initiate early, direct conversations about deployment and continuously manage how individual academic team members may reach their goals even if last-minute changes arise. Our goal is to provide concrete illustrations of how these challenges emerge to help other researchers recognize, reason about, and respond to these challenges in practice. 

The main contribution of our paper is the \textit{detailed documentation} of the hidden methods in our development and deployment process: the interactions, tradeoffs, successes, and failures that shaped each project. Our documentation, recorded by those carrying out the work, highlights these often-invisible details in language that is accessible to other data scientists seeking collaborations with the public sector. We aim to (1) help other researchers recognize and navigate similar situations in their own collaborations and (2) argue that this type of documentation should be more widely shared and recognized in academia.

\section{Related work}\label{sec:related_work}
A large body of work has examined challenges that arise when developing and deploying new technological advances within an organization. We organize this literature around five stages of the research-to-deployment process, while recognizing that these stages frequently overlap and that collaborations may move between them iteratively. Our goal is to provide context for our case studies and highlight how detailed accounts of the development process can complement this literature. 

\paragraph{Establishing collaboration and partner need} 
The literature characterizes collaboration challenges due to differing goals, cultures, expertise, and workflows \cite{coburn2016research, penuel2013negotiating}. In the public sector, \citet{campion2022overcoming} document how barriers to data sharing, misaligned expectations, and limited engagement across organizational hierarchies can complicate collaborations between researchers and government agencies. \citet{majumdar2026hardness} highlight that even identifying collaborators open to co-designing and deploying technological tools can be a major barrier to moving beyond a proof-of-concept stage for many projects. \citet{tomavsev2020ai} propose guidelines for realistic problem selection, building trust, and aligning incentives, while \citet{star2025institutional} discuss the need for ``translating'' between collaborators of different backgrounds and ways of doing this successfully.

\paragraph{Formulating the problem}
\citet{nuseibeh2000requirements} provide an overview of requirements engineering, describing the processes of eliciting and modeling requirements, as well as the challenges of conflicting, implicit, or evolving stakeholder goals. Related work on participatory AI emphasizes the importance of incorporating stakeholder perspectives into system design, while highlighting challenges in ensuring that participation is meaningful and affords stakeholders substantive influence over decisions \cite{Delgado_2023, Birhane_2022}. \citet{passi2019problem} further discuss how translating objectives into computational problems inherently involves decisions (e.g., target variables, proxies), often with overlooked normative implications. In public-sector settings, \citet{veale2018fairness} further examine how the institutional context and needs of practitioners shape the design of algorithmic decision-support systems. Notably, prior work demonstrates how prototypes can help elicit and refine requirements, highlighting the iterative relationship between this stage and the next \cite{bodker1991cooperative, seyff2009exploring}.

\paragraph{Prototype design and development}
Developing prototypes introduces challenges related to the technical feasibility of proposed solutions, including data availability, quality, and interoperability with existing systems \cite{nahar2022collaboration, lawrence2017data, Sambasivan_2021}. In this process, it is crucial to effectively communicate technical constraints and align expectations between stakeholders with differing expertise and priorities \cite{piorkowski2021ai, Passi_2018, Deng_2023}. The development process itself, as well as the concreteness of prototypes and their outputs, can also reveal previously unrecognized operational constraints, conflicting objectives, or discrepancies between the formalized problem and stakeholders' actual needs, necessitating further refinement of the problem formulation \cite{mogensen1992towards, seyff2009exploring, bodker1991cooperative}.

\paragraph{Deployment}
Deploying a technical system requires integrating it into existing organizational infrastructure and workflows \cite{sendak2020real} and local policy contexts \cite{Katell_2020}. Deployments can also be constrained by inflexible or compressed deployment timelines, and rapidly-changing policy environments can necessitate last-minute changes or delays \cite{mozaffar2016taxonomy, bamgboje2025health}. Substantial work also explores challenges with the technical performance of the system itself, where a system's performance in real-world settings may fail to match its performance in development due to issues such as distribution shift \cite{koh2021wilds, beery2018recognition}, feedback effects in response to deployment \cite{perdomo2020performative}, or misalignment between predictive accuracy and system-level outcomes under operational constraints \cite{chan2026deployment}. Even beyond technical integration, deployments must account for how algorithmic tools interact with existing institutional processes and human decision-making \cite{saxena2021framework}.

\paragraph{Handoff and maintenance}
Lastly, the literature identifies several reasons why technical completion or even initial deployment of a system may fail to result in sustained organizational use. One challenge is transferring and retaining knowledge needed for software maintenance \cite{anquetil2007software}; organizations may also have limited bandwidth to integrate and maintain technical infrastructure \cite{sculley2015hidden, nahar2022collaboration} or embed new practices more generally \cite{may2009implementing}. \citet{greenhalgh2017beyond} further identify challenges that can lead to lack of long-term adoption for technologies, such as changing organizational contexts and misalignment between the technology and its intended adopters. 

\medskip
While this literature establishes the prevalence and importance of these challenges, it rarely provides visibility into the actual decisions, interactions, and compromises through which researchers navigate them in practice. Our work builds on this literature by providing a step-by-step account of how many of these challenges arose and were addressed in one multi-year, academic-governmental collaboration. Rather than developing a new conceptual framework or prescribing best practices, we document the context and decisions behind the challenges, comparing two distinct projects. We illustrate how such documentation can provide concrete, transferrable insights for other researchers pursuing similar deployment-focused work.

\section{Background and Positionality}\label{sec:background}
This paper is based on a long-term collaboration between an academic research team and the New York City Department of Parks and Recreation (NYC Parks).
In this section, we provide background on the agency, the academic team, and the collaboration itself, to both contextualize the work described and communicate author positionality. Additional background on the public data ecosystem that enabled this collaboration is provided in \Cref{app:data}.

\subsection{NYC Parks background and team members} NYC Parks operates athletic facilities, nature centers, community gardens, and flagship parks in NYC, covering over 14\% of the city's land. For example, it is responsible for managing and maintaining the over 5{,}000{,}000 trees in NYC, including those lining the streets and located in parks \cite{nycparks_about}. The agency's work spans both long-term planning and day-to-day operations. 

Our primary collaborators at NYC Parks were members of the Data System \& Analytics team, including the Chief of Data \& Operational Strategy. The team is part of NYC Parks' Forestry division and is responsible for maintaining and analyzing the agency's data on forestry and natural areas, which support operational decision-making and a public-facing data portal.
Most relevant to this collaboration, the team coordinates data collection and analysis surrounding the tree census (a decennial count of every public street tree throughout the city, run by volunteers) and the 311 service request system (in which members of the public can submit requests, such as to plant a tree or to report a damaged tree). The 311 system is managed externally by another agency within NYC government, and relevant service requests are routed to the team. 

The Data System \& Analytics team works closely with the Forestry division's operations teams, who carry out the day-to-day work of maintaining trees and responding to service requests.
As such, our collaborators brought both data science and domain expertise, and skills in using data to support operational goals. This combination was crucial for the collaboration, as it allowed them to understand and incorporate the technical work while communicating operational needs and constraints to the academic team. At the same time, their existing responsibilities meant that they had limited time and research-level technical expertise to carry out the projects on their own, which motivated the collaboration with our academic team.

\subsection{Academic team composition} Our academic team consists of academics at multiple career stages (undergraduates, Master's students, PhD students, and faculty) and across the fields of Computer Science, Operations Research, and Information Science. A subset of team members were involved in each project, at various stages and with different levels of abstraction (brainstorming, implementation, mentoring other team members, and communicating with stakeholders). Because the collaboration spanned multiple years, there was turnover in the academic team; e.g., Master's and undergraduate students would join for a semester or summer, while PhD students were involved for multiple years but would also eventually graduate, while new PhD students would join. This introduced the need for substantial coordination between team members. The faculty member involved helped coordinate and maintain context across projects and over time. 

The diversity of the academic team in terms of career stage and disciplinary background was a strength, allowing for a range of goals and skills to be leveraged on the projects. For example, while PhD students are incentivized to focus on methodological novelty and difficulty, Master's and undergraduate students relatively benefit from fast-paced, deployment-oriented applied work that they can add to their portfolios. Similarly, different team members brought different disciplinary expertise, including optimization, data visualization, spatial analysis, and urban data science. The PhD students involved in the projects also had a broader interest and record in collaborating with city agencies \cite{liu2024identifying, agostini2026modeling, chiang2026personalized}, facilitating the mentorship process. As a result, the projects provided hands-on research experience for undergraduate interns and mentoring experience for PhD students, with educational goals shaping project scopes and timelines.

\subsection{Scope of the collaboration} The collaboration with NYC Parks started in Fall 2021. The faculty member was introduced to the agency team by a mutual university connection who was aware of the overlapping interests in understanding how the public's service requests through 311 affect the efficiency and equity of government work. This introduction led to initial meetings in which the government team shared questions and challenges they face, and the academic team shared the types of projects they would be willing and able to pursue. To build trust and develop the collaboration with low risk to each team, the initial project was structured such that: the research team developed a methodology that would then be \textit{applied} to the agency's data (de-risking publication); the project relied primarily, although not exclusively, on publicly available data that the agency already regularly updated via the New York City Open Data Portal (reducing data risks for the academic team and overhead for the agency team); and the agency's main role was to provide domain and data expertise (limiting resource commitments for the agency team relative to deployment-oriented projects). This initial project, focused on understanding disparities in reporting delays to the 311 service request system, was ultimately published with both agency and academic team authors \cite{Liu_2023}.

Over the next four years, the collaboration grew beyond this initial project to include two complementary types of projects: methodological research and the development of tools to directly support agency operations. All of the projects emerged organically due to regular meetings and brainstorming between the academic and agency teams.
On the methodological research side, the initial project led to another academic publication on the agency's operations in responding to service requests \cite{liu2026redesigningservicelevelagreements}.\footnote{This project used publicly available data, with practitioner input on problem formulation.} 
It also inspired related projects on understanding reporting behavior to the 311 system in general, beyond issues handled by NYC Parks \cite{Balachandar_2026, Agostini_2024}. 
Each project was led and executed by a PhD student, with primary goals to make methodological advances and provide analytic insights to support agency decisions.

Parallel to the above projects, there was mutual interest to build tools that could be used directly by the agency to support their operations. Two such projects emerged and are the focus of this paper: a service request dashboard, started in Summer 2023, and a tree planting scheduler, started in Summer 2025. Both were led by undergraduate research interns, with primary mentorship by PhD students. These projects emerged from discussions during our regular meetings, with the agency team surfacing a specific operational need and the teams working together to scope the project and iterate on its design and development over the next several months. 
Rather than prioritizing methodological novelty, these projects primarily aimed to develop useful, deployable tools while providing hands-on research experience for undergraduate interns and mentorship opportunities for PhD students. The methodological and deployment-oriented projects informed one another, allowing the broader collaboration to advance both academic and agency goals.

\section{Case Study 1: Creating an optimized tree planting scheduler}\label{sec:tree-planting}
\label{sec:tree_optimization}
We first describe the design of an optimized street tree planting schedule that addresses heat-vulnerable areas early while satisfying multiple operational constraints, one of two deployment-oriented projects done in collaboration with NYC Parks. In this case study, we highlight how the iteration process uncovered new requirements and preferences, various data interoperability and access issues, and the importance of thorough documentation.

\subsection{Background and existing workflow}

Urban street trees are a form of public infrastructure that mitigate environmental health risks in cities. One particular risk is extreme heat, which causes more deaths than any other natural disaster \cite{nycdohmh_hvi}. In NYC, exposure to extreme heat is unevenly distributed and skewed along socioeconomic and demographic lines \cite{hampton2026attributing}. To capture this variation, NYC calculates a heat vulnerability index (HVI) for each census tract, which estimates on a scale from 1 to 5 how susceptible residents are to heat-related health risks, using the amount of green spaces, surface temperature, and socioeconomic factors \cite{nycdohmh_hvi, gosciak2026scrutinizing}.\footnote{Any given index or predictive score function, especially one generally used, encodes a priority orderings that may be scrutinized \cite{gosciak2026scrutinizing}; we use the HVI as it is available and calculated by NYC, for such usage by agencies.} 
Tree canopy can mitigate extreme heat by providing shade and lowering both surface and air temperatures. 

To inform where to plant these trees, NYC Parks historically used the 311 request system, through which people could request a tree to be planted near them. However, this reactive, request-driven approach did not ensure regular coverage of all regions in the city and did not prioritize heat-vulnerable neighborhoods. In fact, \citet{garg2025heterogeneous} finds that the number of tree planting requests by zip code (controlled for population) was \textit{inversely correlated} with HVI, revealing that planting in response to requests actually biased visits towards areas with less need.

\subsection{New tree planting program: Overview and design goals}
NYC Parks seeks to address these disparities in tree canopy coverage through a new city-wide street tree planting program, starting in 2027 \cite{nycparks_neighborhood_tree_planting_program}. The goal is to increase and maintain neighborhood tree canopy coverage throughout the city on a recurring 9-year cycle, dividing the city into zones and visiting each zone once per cycle. The assignment of zones to specific years within the cycle is to be driven by how urgently they need attention at the time of beginning the initiative, along with a number of operational constraints. NYC Parks will no longer receive specific 311 tree planting requests. The plan has three main components:

\paragraph{1. Collecting Tree Census Data} Since 1995, NYC Parks has run a Street Tree Census every 10 years to collect information on every street tree in the city. After tracking current tree stock, the agency can use this data to compute estimated planting potential (number of trees that could be planted) for each census tract. These data, along with the Heat Vulnerability Index (produced separately by the New York City Department of Health and Mental Hygiene~\cite{nycdohmh_hvi}), serve as the basis for planning, as we will describe later. At the time of working on this project, the last completed census was in 2015 and the 2025 census was in progress, slated to finish in 2026. 

\paragraph{2. Zone Creation} Using the 2015 Tree Census data, NYC Parks partitioned the city into contiguous zones of similar planting potential (shown in \Cref{fig:phase_schedule}). Each zone is a collection of adjacent census tracts. By the time our collaboration on the project started, NYC Parks had already defined and released zones (created manually in GIS) that they were satisfied with, so we treat zones as fixed and focus only on scheduling, even though one could imagine optimizing this component, either separately or in conjunction with zone scheduling. The plan is then to visit each of these zones sequentially; we next describe how the order of these visits is determined. 

\paragraph{3a. Scheduling: Recurring 9-Year Planting Cycle (2027+)}
Following a 2-year transition plan (described below), NYC Parks plans to begin a recurring 9-year cycle for visiting zones throughout NYC. The purpose of this cycle is to systematically expand and maintain canopy coverage across the entire city. Several operational and policy constraints were stated upfront: 
\begin{enumerate}
    \item All zones must be visited exactly once per cycle. 
    \item At least one zone per Community Board\footnote{NYC is organized into 59 Community Boards that each serve as local advisory bodies.} (with a few exceptions) must be visited in each 3-year phase of the cycle.
    \item 1,300 trees per Community Board can be planted per year, due to current operational capacity.\footnote{We also hard-code a few exceptions discussed with NYC Parks. For instance, the manual schedule violates the max-trees-per-Community Board Constraint (3) for 5 different Community Boards, so we allow our model to exceed the constraint for at most one of these Community Boards per year.}

\end{enumerate} 
Subject to these constraints, the objective is to serve the highest-HVI zones first.

Prior to our collaboration, a member of the NYC Parks team developed a preliminary schedule for the planting cycle, using a spreadsheet to manually assign zones to years. This manual schedule incorporated many (but not all, as we later discovered) of the operational constraints, but constructing it required extensive manual effort and could not fully optimize the prioritization of heat-vulnerable areas. Furthermore, because data for the 2025 Tree Census is expected to be available shortly before the start of the first cycle, the agency anticipates needing to quickly revise the schedule before the cycle begins in 2027.
As such, our goal was to work with NYC Parks to build an \textit{automated} scheduling tool that would improve upon the current allocation and reduce the cost of updating the schedule after the new Tree Census concludes. 

\paragraph{3b. Scheduling: Transition Plan (2025-2026)}
Before the full recurring cycle begins, NYC Parks is implementing a two-year transition plan to make early progress in high-priority areas. Specifically, this transition plan was intended to target heat-vulnerable parts of the city while remaining feasible under existing operational and contractual constraints. The schedule was not organized based on zones created in stage 2, meaning that while some zones are fully visited during the transition plan, some zones are only partially covered (as explained below, the academic team did not realize this immediately). In total, the transition plan fully stocks 38\% of the most heat-vulnerable areas (HVI 4 or 5), as shown in \Cref{fig:hvi_transition_plan}. 

\begingroup
\setlength{\textfloatsep}{10pt plus 1pt minus 2pt} 
\begin{figure}[!t]
    \centering
    \begin{subfigure}[b]{0.48\linewidth}
        \centering
        \includegraphics[width=\linewidth]{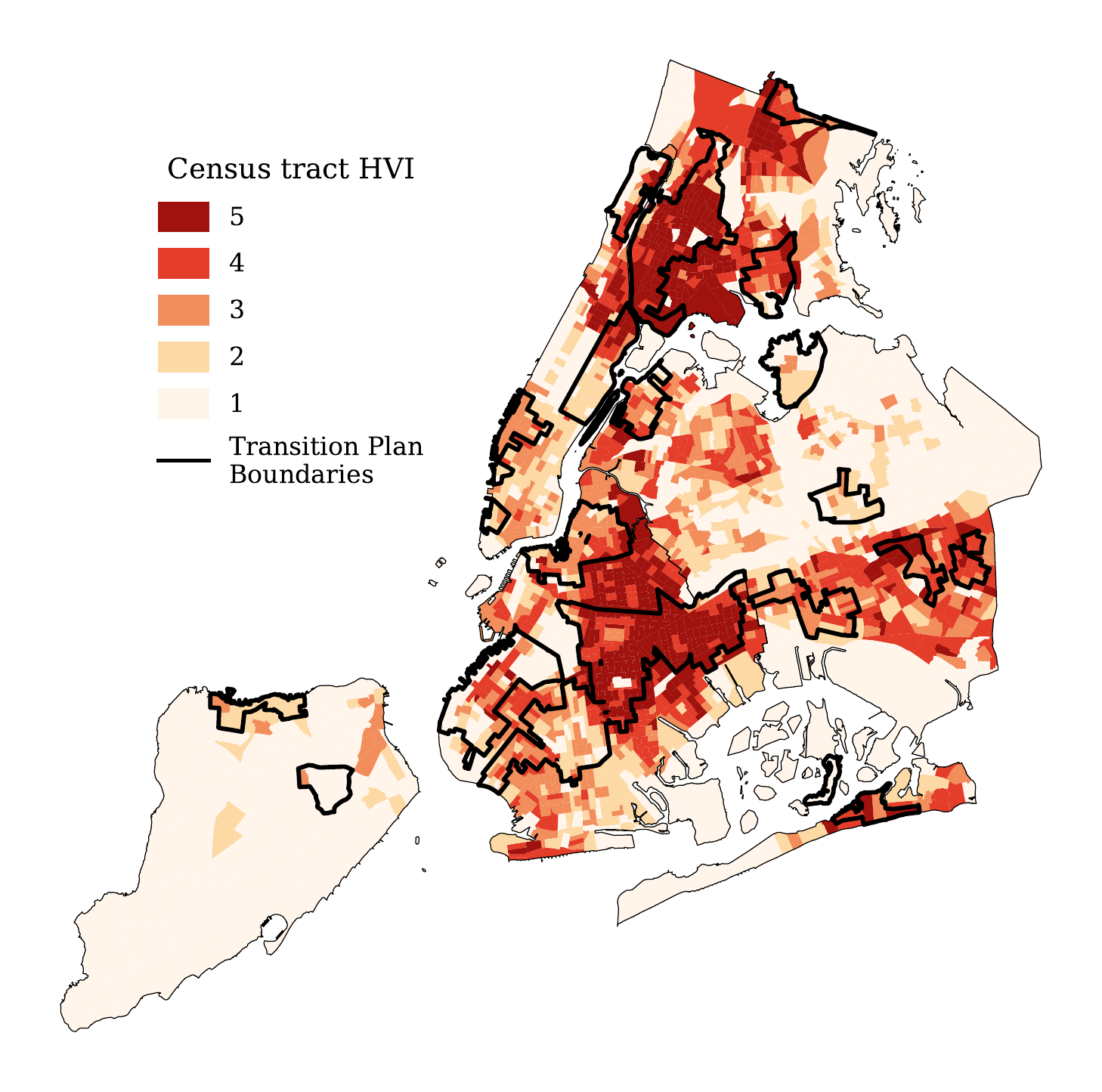}
        \caption{\textbf{HVI Scores by census tract (2023).} Many high-HVI areas are targeted during the 2025-26 transition plan.}
        \label{fig:hvi_transition_plan}
    \end{subfigure}
    \hfill
    \begin{subfigure}[b]{0.48\linewidth}
        \centering
        \includegraphics[width=\linewidth]{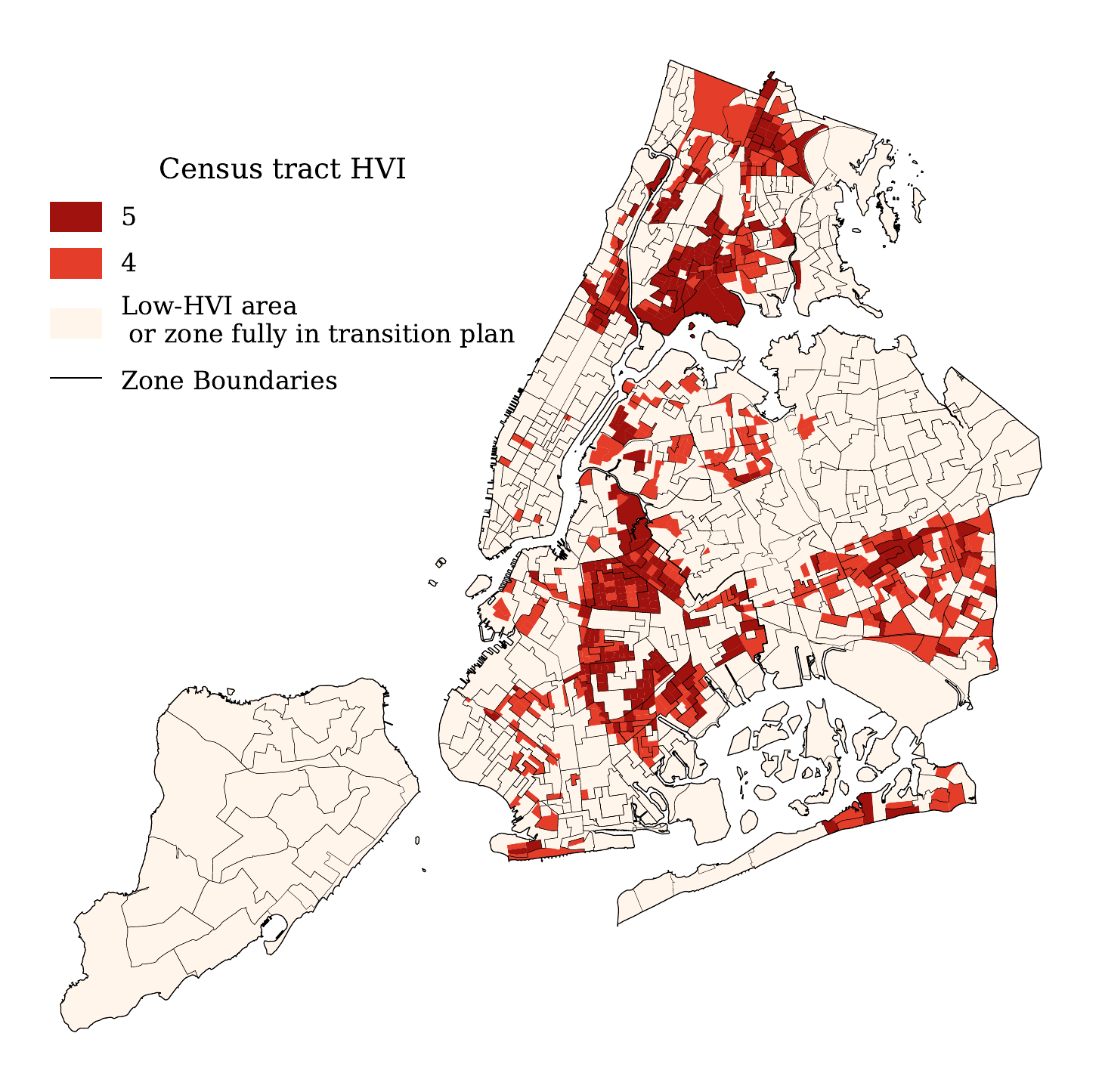}
        \caption{\textbf{City zone division and remaining high-HVI areas.} We highlight high-HVI areas in zones that were not fully covered in the transition plan.}
        \label{fig:hvi_zones}
    \end{subfigure}
    \caption{Distribution of the Heat-Vulnerability Index (HVI) in New York City and how NYC Parks addresses regional disparities and accessibility gaps.}
    \label{fig:combined_hvi_maps}
\end{figure}
\endgroup

The project began with what appeared to be a well-defined optimization task: generate a schedule for planting a given set of zones, to prioritize heat-vulnerable areas while satisfying a given set of operational constraints. The following discussion reveals the way in which this picture was incomplete, and how these became more concrete throughout the design process. 

\subsection{Iterative design process for optimized tree planting scheduler}

We designed a mixed-integer programming model to generate a 9-year planting schedule that satisfies the agency's given operational constraints while optimally improving early coverage in heat-vulnerable areas. We use Python and the open-source optimization library PuLP, so that our code can be easily transferred and run by NYC Parks as needed.
While we did leverage public data, our model development also relied in part on internal agency data.
This necessitated constructing temporary workarounds for delays in access to some of the internal data; maintaining progress while waiting for agency data was important especially since much of the work for this project was done by an undergraduate summer intern, inducing a relatively short timeline. 

A question we faced early on was how to incorporate the manual schedule into the design process: we could either view it as a gold standard and aim to develop an automated system for scheduling so as to simply decrease the amount of time it would take to create an equivalent schedule on new data, or we could view this schedule as a baseline and try to \textit{further} optimize for the agency's overall goals (prioritizing heat vulnerable areas while meeting the geographic balance and other constraints). After discussing with NYC Parks, we concluded that the manual schedule was \textit{not} a gold standard, and that we should just optimize for heat vulnerability goals among all schedules satisfying the given constraints. However, comparisons between our solution and the manual solution (along with feedback sessions with NYC Parks) did end up revealing some under-specified constraints; the manual schedule therefore ended up shaping our design in addition to serving as an evaluation baseline. These led to further iterations of the model, detailed below. 

\subsubsection{Iteration 1} 
In this iteration, we translated the originally-stated constraints and objective into a precise optimization problem. Most of the focus in this iteration was on what counts as a feasible solution, and from there we decided on an instantiation of an objective function that would properly prioritize early visits to high-HVI areas. 

\paragraph{Constraints} We encoded the three given constraints specified above. In the implementation process, we also quickly realized that the specifications were not complete. Since the objective rewards serving high-HVI zones as early as possible, the model front-loaded the schedule: zones were assigned to the earliest possible year unless prohibited by Constraint (2), which requires one visit to each Community Board in each 3-year phase. The outcome was mathematically consistent with the stated objectives but operationally unrealistic, as it assigned more trees to be planted in the first few years of the cycle than would be possible to plant. This surfaced an implicit balancing constraint that had been embedded in the manual schedule but not initially articulated as a formal requirement. We worked with NYC Parks to formalize this with two new constraints: (4) no more than 20,000 trees planted per year, and (5) the sum of pairwise deviations between years in trees planted per year cannot exceed 10,000. 

\paragraph{Objective}
Given the HVI and planting potential data by zone, we generate a schedule that complies with all of the given constraints while prioritizing assignment of high-HVI zones to earlier years in the cycle. More specifically, among schedules satisfying the constraints, our mixed-integer program finds a solution that maximizes the ``HVI-impact'': the sum over each zone's average HVI multiplied by the number of trees planted in that zone, with a time weight based on the year it is served. The number of trees planted in each zone is constrained by its estimated planting potential and operational capacity constraints. Because the objective is increasing in the number of trees planted, the model favors planting up to each zone's planting potential, subject to the operational capacity and balancing constraints. Since HVI values are reported at the census tract level, the ``average HVI'' value is simply the mean HVI value over all census tracts in the zone. 

We set the time weight for a year $y$ as an exponentially decaying function $e^{-0.1 \cdot (y-1)}$ with moderate steepness, where serving a zone one year earlier increases its HVI impact by approximately 10\%. We converged on this after experimenting with various linear and nonlinear time weight functions, and receiving feedback from our NYC Parks stakeholders. We found that the time weight function had a large impact on the resulting schedule, in part because the strictness of Constraint (2) to visit each Community Board in each 3-year phase often induced direct tradeoffs between zones: assigning one high-HVI zone earlier could require delaying another zone by multiple years. More steep time weight functions tended to overvalue the earliest assignments, producing schedules that concentrated the highest-HVI zones in the first year while pushing other high-HVI zones much later in the cycle. We choose our time weight to avoid this behavior, prioritizing earlier service to high-HVI zones but not so aggressively that it maximized year-1 HVI impact at the expense of the rest of the cycle. 

\paragraph{Feedback}
We worked to communicate technical decisions at the level of abstraction for the agency team to provide useful feedback. For example, for the time weight function, we focused on the operational implications of various options, rather than the actual mathematical functions we were considering.
Discussing the implementation and presenting the proposed schedule from this model to NYC Parks revealed a few necessary changes. 

First, we realized that our earlier discussions had not revealed the need to account for planting already occurring during their \textit{transition plan}. During 2025 and 2026, before the 9-year cycle begins, NYC Parks plans to restock certain areas of the city (shown in black boundaries of \Cref{fig:hvi_transition_plan}). Since they were already receiving service, these zones should not be scheduled in the early years of the cycle. This issue surfaced because we realized there were many high-HVI zones that our model was able to schedule early, whereas the manual schedule deferred them to year 7 or later (we had originally assumed the observed spike in year 7 high-HVI assignments was simply due to Constraint (2) to visit each Community Board in each 3-year phase). The discrepancy prompted further discussion and clarified the additional constraint of adding a buffer after the transition plan.

The second key change that we identified in our discussions was that although NYC Parks is constrained to scheduling at the zone level, the ultimate goal is to cover heat-vulnerable \textit{area} as early as possible. This revealed that defining the objective in terms of heat-vulnerable land area (as much as possible given our access to census tract HVI values) per zone would better achieve NYC Parks' true goal, as opposed to a simple average over census tracts as we had implemented. 

\subsubsection{Iteration 2} We iterate on our previous model by extending it in two ways: we incorporate the transition plan into the scheduling constraints and incorporate land area into the heat vulnerability measure used in the objective function. 

\paragraph{New constraint} We added one new constraint in this iteration: (6) ensure that zones planted in the 2025-2026 transition plan were not revisited too early once the 9-year cycle starts. The manual schedule used a very long buffer, with most zones visited during the transition plan deferred for a full 8 years. 

In order to visualize and compare different solutions as we introduced new decisions into the model, we wanted shapefiles for both the planting zones and transition plan. We eventually acquired these from NYC Parks, but in the weeks between discussing the need for the files and receiving them, we found a workaround by extracting the corresponding JSON data from the NYC Parks website. Upon doing this, attempting to implement the new constraint revealed an additional complication: the areas covered in the transition plan did not actually align with the zones we were scheduling. Many zones were only partially covered in the transition plan, creating ambiguity over how to handle them in the model. Following more discussion with our collaborators, we addressed the situation by only considering zones as ``visited'' if they were covered fully by the transition plan. 

We were left with two main issues regarding the proposed \textit{length} of the time buffer. First, an 8-year buffer (as implemented in the manual schedule) tied the recurring cycle schedule very rigidly to the transition plan, essentially locking in transition-plan zones into years 7 or later of the recurring cycle. Second, imposing this constraint actually made the optimization problem \textit{infeasible}: it was not possible to serve all transition-plan zones in year 7 or later while simultaneously satisfying Constraint (2) to visit each Community Board in each 3-year phase---and the manual schedule actually had many exceptions to the hard constraints we had been given. This led to ambiguity on how to generalize decisions made in the manual schedule to our optimization model. In particular, it was unclear when constraint violations in the manual schedule were intended, whether an 8-year buffer was truly desirable, and how to prioritize this requirement relative to other constraints and objectives. 

We started implementing a transition plan buffer with design flexibility while we gained more clarity on these questions, using these infeasibility results and trade-offs to guide concrete discussions with NYC Parks about where to prioritize certain constraints and where to allow exceptions. For instance, the conversations also emphasized that Constraint (2) to visit each Community Board in each 3-year phase indeed was a hard constraint due to policy considerations, and one that we could not shift even as it may affect the objective or the transition plan Constraint (6). This buffer hyperparameter is easy to change, but for now we implement the model with a 3-year buffer (zones planted in 2025 cannot be planted again until 2028); this instantiation ensures that recently planted areas cannot be revisited immediately, while preserving model feasibility and allowing a zone to be revisited soon if the updated census reveals that the zone still does have large planting potential after the transition plan.

\paragraph{Revised objective} We also revised the model's objective function to prioritize zones using an area-weighted measure of heat vulnerability, rather than an unweighted average of census tract heat vulnerability. While discussing this implementation, NYC Parks stakeholders also expressed that the maximum HVI in a zone was generally a more important consideration than just the average. To balance these considerations, we calculate an HVI-based priority score for each zone as follows: we use a quadratic function $f(x) = x^2 / 5$ of each census tract's HVI to more heavily weight high-HVI values, and then average these values \textit{weighted by census tract area} (as a fraction of zone area). This places greater emphasis on especially high-HVI tracts while still accounting for the amount of area affected. This HVI-based priority score is then used as before: among schedules satisfying the constraints, we return a solution that maximizes the sum over each zone's HVI-based priority score multiplied by the number of trees planted in the zone and a time weight based on the year it is served.

\paragraph{Feedback} When discussing this completed iteration of the model in a meeting with NYC Parks, we surfaced one more policy-influenced constraint: NYC Parks has already published a coarse version of its manual schedule for the upcoming 9-year cycle on its website. It consists of maps where each zone is highlighted by its assigned phase (a 3-year period in the cycle: 1-3, 4-6, 7-9). Therefore, NYC Parks prefers a solution that does not increase the promised wait time for any specific zone.

\subsubsection{Iteration 3 (final)} Finally, we add one more constraint: (7) each zone must be assigned to the same or an earlier phase than that of the manual solution. We relax this constraint for three zones, due to their initial assignment in the manual schedule violating the transition plan Constraint (6); but we enforce that these are only pushed back \textit{one year}. The model satisfies the constraint for all other zones, and even pushes 46 zones at least one phase earlier than their original assignments (total net phase change of -64) while satisfying all other constraints and improving early high-HVI coverage. 
The objective function remained the same. With this, we converge on our final model (further detailed in \Cref{appendix:trees}). 

\subsubsection{Discussion of iterative design process}

The tree-planting schedule project was an iterative and highly collaborative process with the NYC Parks Data System \& Analytics team. Originally, the team had defined a preliminary set of rules and goals, but many preferences were not fully specified. This meant that after meeting the key requirements, we surfaced other requirements and preferences that were not specified before. Specifically, our iterations revealed new constraints, modifications to the objective function, and trade-offs between conflicting constraints. 

Providing concrete solutions during our regular meetings enabled NYC Parks to articulate more specific \textit{preferences} over solutions, as well as to identify \textit{requirements} that had not previously been surfaced (e.g., the transition plan, alignment with previous communications). This iterative process for providing concrete points of comparison and evaluation helped generate clearer direction for refining the model. Ultimately, this collaboration highlighted the importance of using model outputs not just as solutions but also as a tool for eliciting and refining stakeholder preferences.

Throughout this process, we documented each stage of the pipeline, including data setup and cleaning, model formulations, and visualizations. For each major model revision, we saved both the code and resulting schedules separately, creating a record of past iterations and how key parameters affected outcomes. This organization improved development efficiency, made it easier to communicate and justify modeling decisions, and supported future use of the system, particularly because the model is expected to inform scheduling in 2026-2027 (after the 2025 Tree Census), over a year after the original development. \Cref{tab:iterations} summarizes the changes to the objective and constraints across these iterations.

\begin{table}[tb]
\centering
\small
\setlength{\tabcolsep}{4pt}
\renewcommand{\arraystretch}{1.2}

\begin{tabularx}{\textwidth}{>{\raggedright\arraybackslash}p{2.3cm} >{\raggedright\arraybackslash}p{5cm} X}
\hline
& \textbf{Objective} & \textbf{Constraints} \\
\hline

\textbf{Preliminary} \newline \textbf{Design Goal}
& Prioritize high-HVI coverage
&
\begin{enumerate}[label=(\arabic*), leftmargin=*, nosep]
    \item All zones must be visited exactly once per cycle
    \item At least one zone per Community Board must be visited in each 3-year phase of the cycle
    \item No more than 1,300 trees per Community Board can be planted in each year
\end{enumerate}
\\
\hline
\textbf{Iteration 1}
& $\sum_{z\in \text{zones}} f(z) \cdot p_{z,y_z} \cdot w(y_z)$ 
\begin{itemize}[leftmargin=*]
    \item $f(z)$ = mean(\{HVI($c$) for census tract $c$ in $z$\})
    \item $y_z$ = year assignment of $z$
    \item $p_{z,y_z}$ = \# trees planted in $z$
    \item $w(y) = e^{-0.1\cdot(y - 1)}$ 
\end{itemize}
&
(1)-(3)
\begin{enumerate}[label=(\arabic*), leftmargin=*, nosep]
    \setcounter{enumi}{3}
    \item No more than 20,000 total trees planted per year
    \item Sum of pairwise deviations between years in trees planted per year cannot exceed 10,000
\end{enumerate}
\\
\hline
\textbf{Iteration 2}
& Same as Iteration 1, but 
\begin{itemize}[leftmargin=*]
    \item $f(z) = \text{sum}(\{\frac{\text{HVI}(c)^2}{5}\cdot \frac{area(c)}{area(z)}$ for census tract $c$ in $z$\})
\end{itemize}
&
(1)-(5)
\begin{enumerate}[label=(\arabic*), leftmargin=*, nosep]
    \setcounter{enumi}{5}
    \item Zones visited in the transition plan should not be revisited for at least $k$ years (instantiated as $k=3$)
\end{enumerate}
\\
\hline
\textbf{Iteration 3}
& Same as Iteration 2
&
(1)-(6)
\begin{enumerate}[label=(\arabic*), leftmargin=*, nosep]
    \setcounter{enumi}{6}
    \item Zones must be assigned to a phase no later than in the released manual schedule
\end{enumerate}
\\

\hline
\end{tabularx}
\caption{Summary of iterative optimization process. The objective function and the optimization constraints evolved through the iterations of the model, either due to feedback from NYC Parks or new empirical findings from the research team. A few exceptions to the constraints (as discussed with the NYC Parks team) were hard-coded into the model to ensure feasibility or align with other operational decisions.}

\label{tab:iterations}
\end{table}

\subsection{Outcome: Analysis, handoff, and planned usage}

\begin{figure}[t]
    \centering
    \begin{subfigure}[b]{0.44\linewidth}
        \centering
        \includegraphics[width=0.85\linewidth]{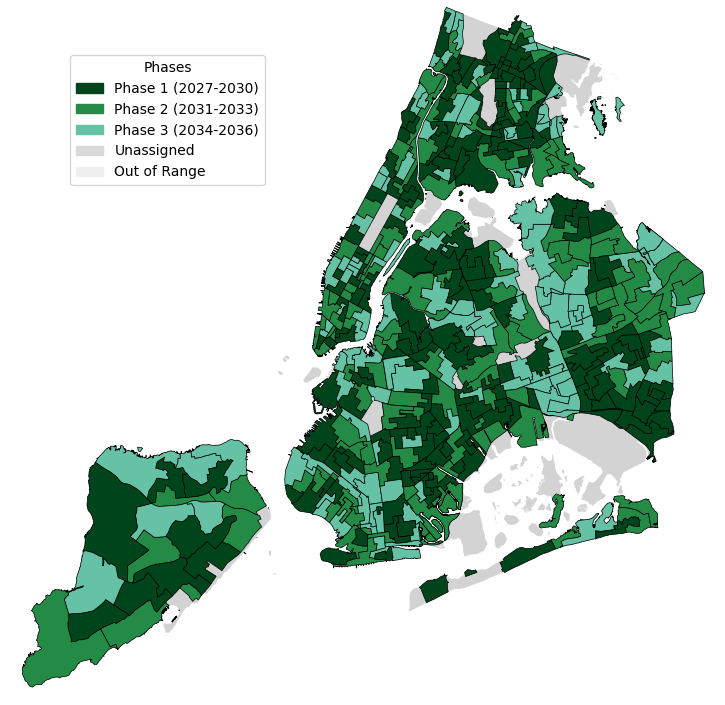}
        \caption{NYC Map labeling each zone with its assigned phase in our model's solution.}
        \label{fig:phase_schedule}
    \end{subfigure}
    \hfill
    \begin{subfigure}[b]{0.54\linewidth}
        \centering
        \includegraphics[width=\linewidth]{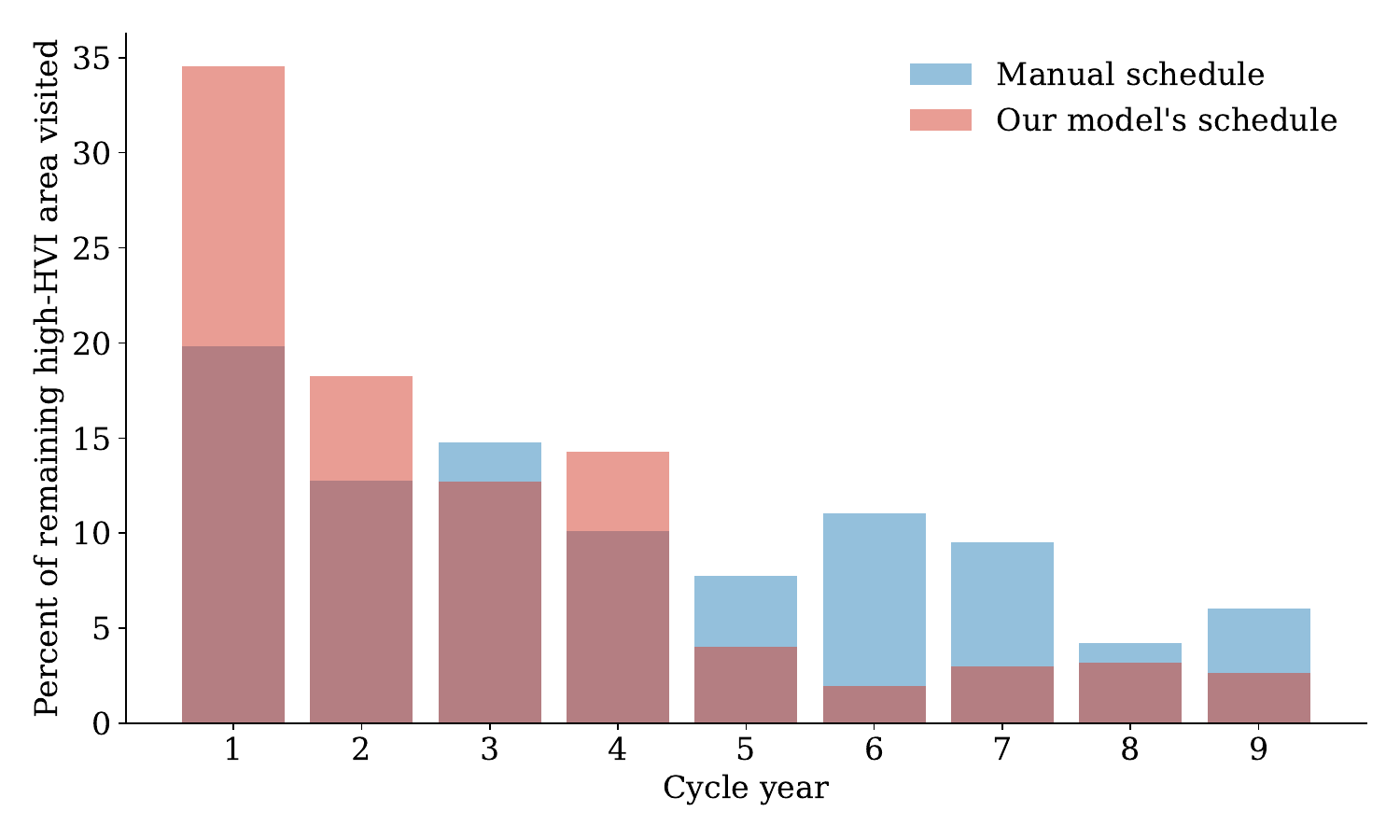}
        \caption{The percentage of high-HVI area first visited in each year of the cycle. Our model's schedule more strongly prioritizes early coverage of high-HVI area.}
        \label{fig:hvi_prioritization}
    \end{subfigure}
    \caption{\textbf{Final schedule: map and high-HVI prioritization}}
    \label{fig:final_hvi_schedule}
\end{figure}

To evaluate our model, we use 2015 Tree Census data to generate a planting schedule and evaluate its projected outcomes.\footnote{Once the new Tree Census data is available, we could use our model on new data and evaluate its output schedule accordingly.} As shown in \Cref{fig:phase_schedule}, our model schedules visits to the majority of heat-vulnerable areas in Bronx and Brooklyn (that were not covered in the transition plan) at the beginning of the 9-year schedule. More precisely, we examine the amount of high-HVI (HVI = 4 or 5) area visited at the beginning of the 9-year cycle. The transition plan covers 38\% of all high-HVI area; the schedule produced by our model would visit 53\% of the \textit{remaining} high-HVI area within the first 2 years of the cycle, while the manual schedule would visit 32\% (\Cref{fig:hvi_prioritization}).\footnote{Some high-HVI zones are revisited in our schedule (10\% of all high-HVI area), as the 3-year buffer allows zones visited in 2025 to be revisited in 2028; we exclude these in our analysis, only considering \textit{new} high-HVI area covered. If the new Tree Census reveals changes in planting potential following the transition plan, our model run on the new data would prioritize the remaining high-HVI areas.}

The model achieves two goals at once: it automates an otherwise tedious process, allowing for quick adaptation as new Tree Census or other data is received, \textit{and} it better optimizes for early visits to heat-vulnerable areas. 
It is planned that NYC Parks will use it to inform the final schedule (starting in 2027), once data from the 2025 Tree Census is available. 

We have documented and transferred our code to the agency team. We note that the choice of PuLP as the optimization modeling tool was partially due to it being usable through Python and compatible with open source solvers. Thus, while the academic team may be available to help run the tool, this is not strictly necessary; it can be used for free and with no additional expertise required than what the agency team possesses. 

\section{Case Study 2: Building a service request performance dashboard}\label{sec:dashboard}
\label{sec:process_building}

We now describe the design of a public \textit{performance dashboard} based on open administrative data from NYC Parks. The goal of this project was to present tailored performance insights to help with internal decision-making, with a secondary goal of designing it such that the interface could be interpretable and informative to city residents as well. 
Through this case study, we highlight challenges in designing for stakeholders with varying (or even competing) needs and the impact of organizational changes on deployment-focused projects. Furthermore, we note the challenges associated with dual goals (private and public usage), that may have contributed to the lack of a deployment.

\subsection{Background and existing workflow}
NYC Parks receives a large volume of service requests (SRs) through 311, the Parks website, and internal channels. These requests include incidents such as damaged trees, pruning needs, and other hazards. Since 2015, NYC Parks' Forestry division has recorded over one million SRs, averaging approximately 100,000 new requests annually during 2016--2025~\cite{nycparks_forestry_service_requests}. SRs are an important source of information for allocating field staff, identifying recurring problems, and monitoring operational performance throughout the city.

Many NYC Parks stakeholders interact with SRs at varying levels of granularity. NYC Parks \textit{Borough Forestry managers} are responsible for scheduling work and allocating resources in response to SRs within their jurisdictions. They are primarily concerned with Key Performance Indicators (KPIs) such as the number of SRs created, reviewed, pending action, and closed, as well as measures of response or resolution time.
 
This decentralized decision-making necessitates that each Borough Forestry manager know outcomes at the Borough level. NYC Parks \textit{leadership} oversee Borough Forestry managers and are interested in similar KPIs at a higher level of abstraction: they might be interested in city-level resolution times or comparing times across Boroughs, or where citywide backlogs are concentrated. The NYC Parks \textit{Data System \& Analytics team} curate and validate administrative data, share it internally, and publish it through the Open Data Portal. They were again our central collaborators in the dashboard design process. Finally, the \textit{general public} wants transparency on how SRs are handled, especially in their own neighborhoods. 

\begin{figure}[!tbp]
    \centering

    \begin{minipage}{\linewidth}
        \centering
        \begin{subfigure}[c]{0.4\linewidth}
            \centering
            \includegraphics[width=\linewidth]{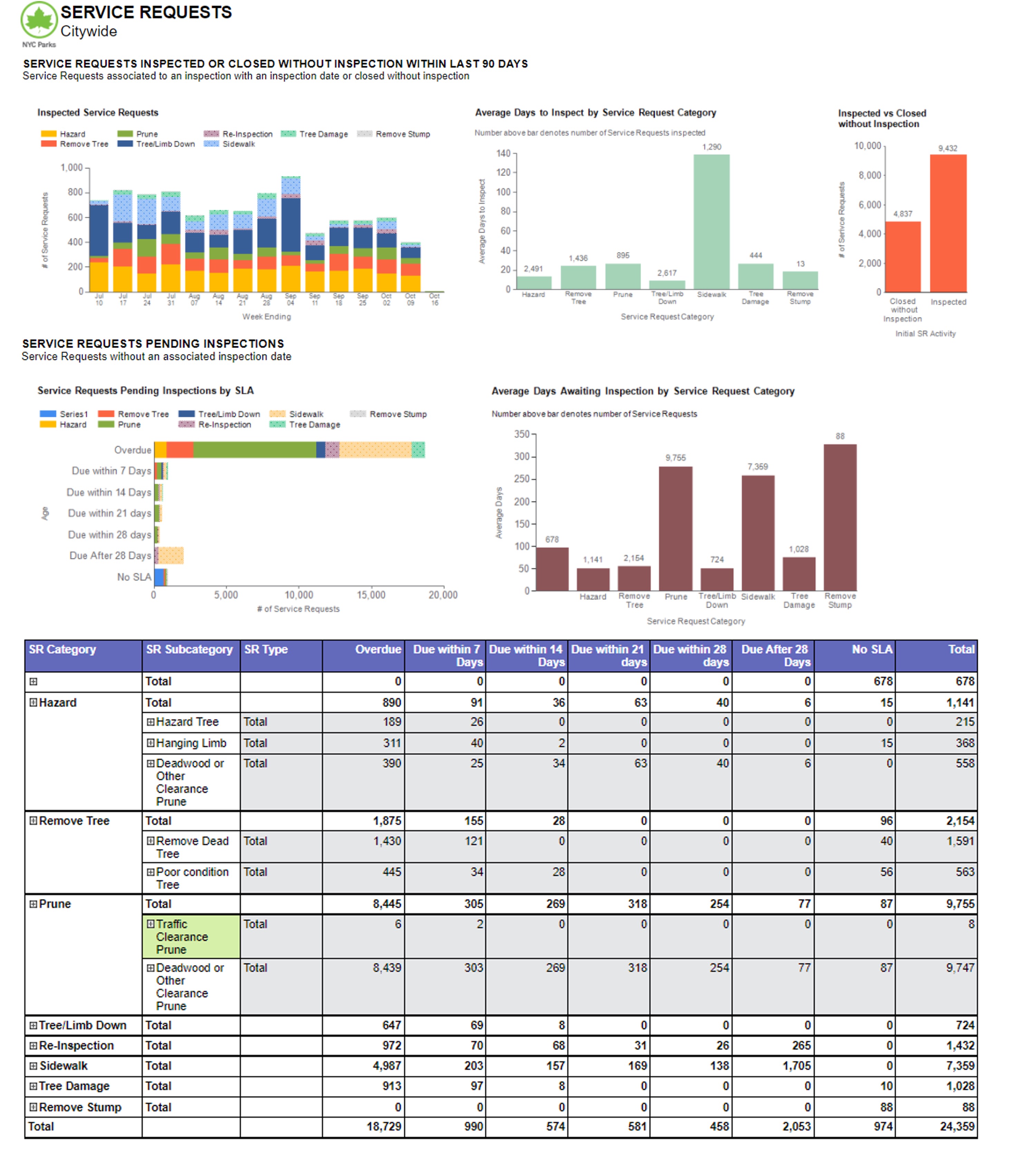}
            \caption{Existing dashboard}
            \label{fig:existing_dashboard}
        \end{subfigure}
        \begin{minipage}[c]{0.4\linewidth}
            \centering
            \begin{subfigure}[b]{\linewidth}
                \centering
                \includegraphics[width=\linewidth]{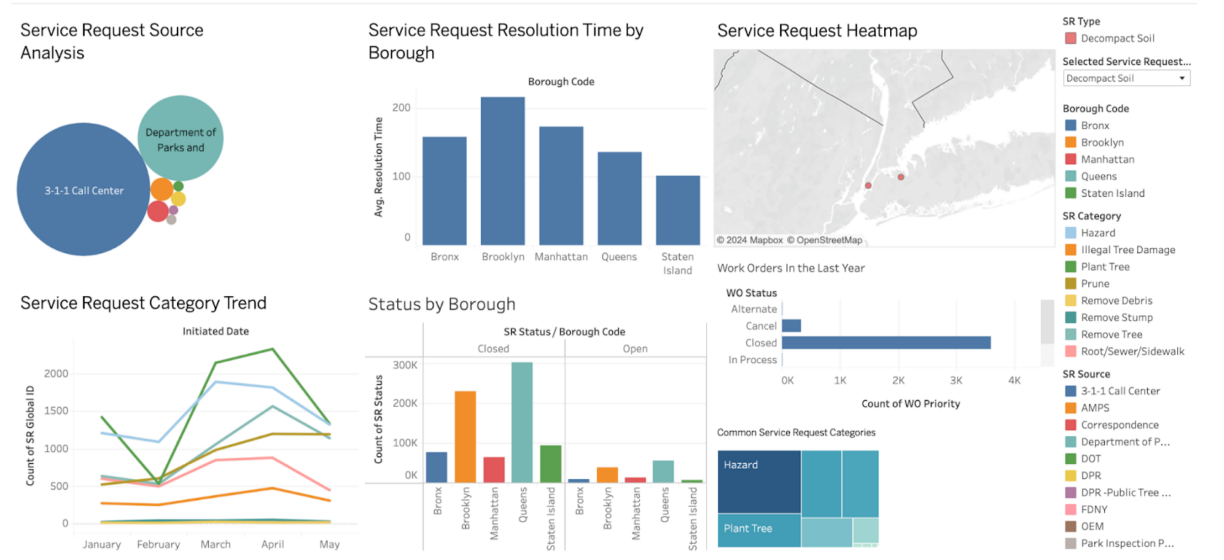}
                \caption{Iteration 0}
                \label{fig:dashboard_iter0}
            \end{subfigure}

            \vspace{0.75em}

            \begin{subfigure}[b]{\linewidth}
                \centering
                \includegraphics[width=\linewidth]{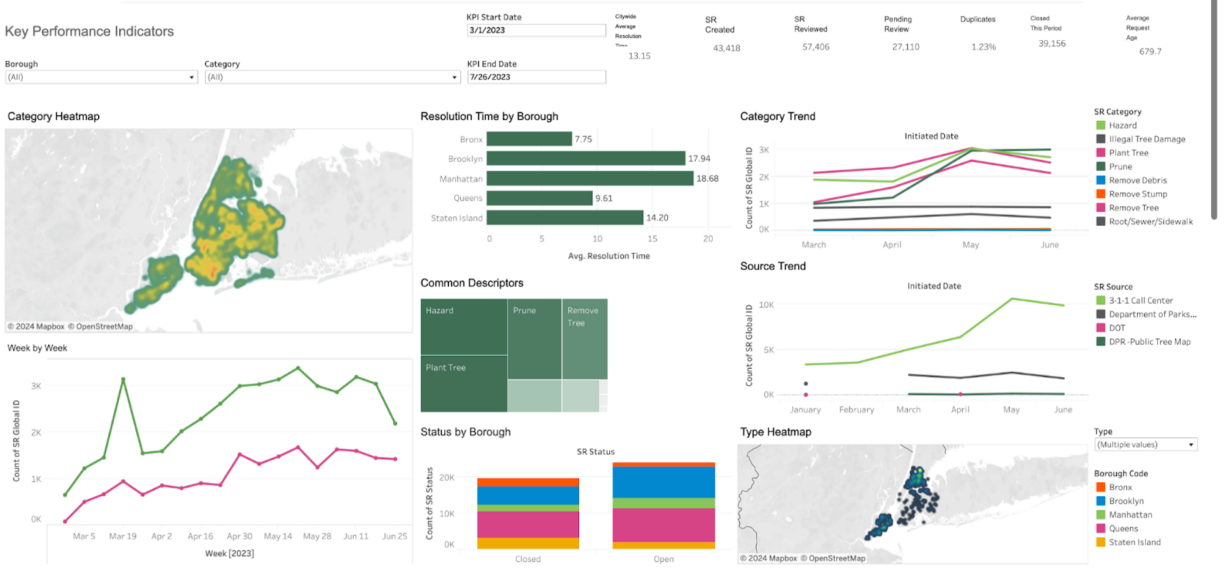}
                \caption{Iteration 3}
                \label{fig:dashboard_iter3}
            \end{subfigure}
        \end{minipage}
    \end{minipage}

    \vspace{1em}

    \begin{subfigure}[b]{0.6\linewidth}
        \centering
        \includegraphics[width=\linewidth]{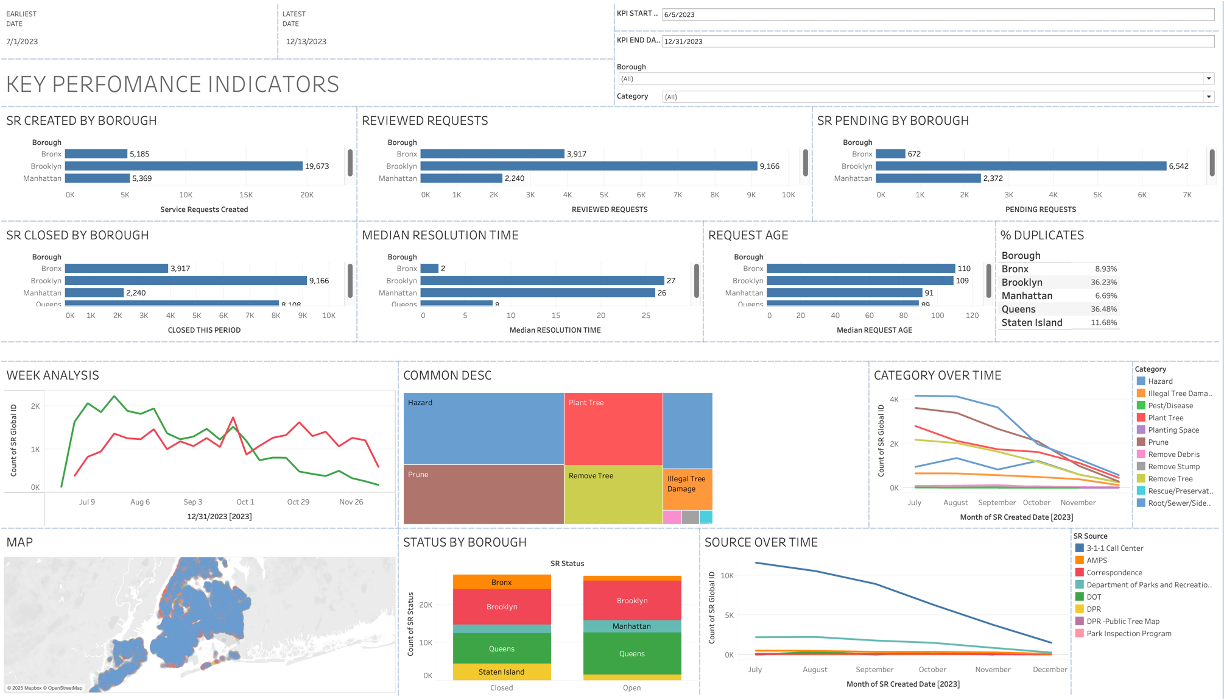}
        \caption{Iteration 5}
        \label{fig:dashboard_iter5}
    \end{subfigure}

    \caption{Dashboard iterations. Iterations 3 and 5 add filters, prominent KPIs, and persistent cross-Borough comparisons.}
    \label{fig:dashboards}
\end{figure}

Before our collaboration, NYC Parks used an existing operational dashboard (shown in \Cref{fig:existing_dashboard}) designed for internal NYC Parks users, especially Borough Forestry managers. But this dashboard lacked many operationally-critical metrics---KPIs and analysis were done by another team and shared with Borough Forestry managers on a monthly cadence (and on an ad-hoc basis) to answer questions. This created a need for a tool that could provide these insights and other metrics to Borough Forestry managers in an accessible way. 

\subsection{New dashboard: Overview and design goals}
NYC Parks hoped to design a new dashboard that would make KPIs and other analytical metrics more accessible to Borough Forestry managers, who previously relied on external teams to compute and send these metrics to them. The academic team proposed a second goal: making the dashboard useful to the public, as part of its educational mission. 

This created an additional design challenge. Internal dashboards are often designed primarily for expert users, prioritizing the inclusion of detailed, technical data over interpretability. On the other hand, public-facing dashboards are typically designed for ease of comprehension and navigation, often leading them to rely on highly aggregated data that has limited value for operational decision-making. Our goal was to design a new dashboard that could serve all of these audiences and their unique use cases simultaneously. The re-design focused on three key limitations of the existing dashboard. 

\textit{Lacking access to operationally-critical KPIs.} Borough Forestry managers needed many KPIs for their decision-making that were not provided by the existing dashboard. For instance, the dashboard presented KPIs only over the past 90 days; this made it difficult for Borough Forestry managers to gain insight on their own jurisdictions or particular categories of work, which we determined to be key needs for their work. Stakeholders sought additional KPIs, finer-grained detail, and maps and other visualizations.

\textit{Limited geographical context.} SR counts can be difficult to interpret without location information. For instance, 100 hazard requests distributed across the city may reflect ordinary demand, while 100 hazard requests concentrated in one neighborhood may indicate an underlying local problem. The existing dashboard largely obscured this type of detail for SRs.

\textit{Limited numerical context.} The visualizations in the existing dashboard convey many statistics without helping users assess which patterns are most important. For example, average delay by category is much harder to interpret if the chart does not also make clear the number of requests in each category. A high average delay for a category with very few requests may be much less important to address than one in a high-volume category. Focusing on a few chosen KPIs, while making others available, would better steer user attention.

These shortcomings limited the dashboard's value for both internal decision-making and broader public transparency. Honing in on these key issues guided the design problem in our collaboration: the agency wanted the new dashboard to support filtering, comparisons, and contextual interpretation. 

\subsection{Iterative design process for dashboard}
Based on the agency's existing workflows and skillsets, we decided to build the dashboard in Tableau, as opposed to a custom code-based interface. Despite designing for multiple groups of stakeholders, the iterative prototyping and stakeholder feedback process was primarily with the NYC Parks Data System \& Analytics team; their role at NYC Parks allowed them to draw upon both technical familiarity with the data and a broad understanding of various internal users’ needs.

In our meetings, we prepared short demonstrations showing how a user might interact with the dashboard to complete a specific task, and then shared an online version of the dashboard that stakeholders could explore on their own (including a description of each panel to help them navigate the dashboard in real time). This process helped us efficiently elicit reactions regarding how users would actually use each iteration of the dashboard. 

\subsubsection{Iteration 0}

Our initial prototype focused on identifying the most useful kinds of visualizations and the main capabilities of the dashboard (\Cref{fig:dashboard_iter0}). We number it 0, as it was not meant to be a usable dashboard, but rather to illustrate the potential of different visualizations. This ``Iteration 0'' included three broad classes of visualizations. 

First, we used a \textit{treemap} to display the relative prevalence of various SR categories: each category is shown as a rectangle with area proportional to its request volume. Relative to pie charts, they provide a quick sense of which categories dominate the workload and remain effective even with many categories \cite{siirtola2019piecharts}, making them useful for the 11 SR categories that we display. 
Second, we used \textit{maps} to provide geographic context. This can provide insight on questions such as whether certain neighborhoods disparately experience persistent hazards, whether requests are clustered in particular areas, and whether response patterns differ by area. 
Third, we used \textit{line charts} to show how request volume changes over time, by Borough.

\paragraph{Feedback} Our NYC Parks collaborators gave feedback that the dashboard needed more flexible filtering: users may want to subset the data by Borough, category, and time period, or to move fluidly between high-level and low-level views of the data. They also highlighted that, in addition to having plots that displayed various KPIs, highlighting the actual numbers for important KPIs would be more effective. These became the focus of our next iterations. 

\subsubsection{Iterations 1-3 (feature iteration)}

The next 3 iterations of the dashboard focused on turning the prototype into a more effective decision-support tool, guided by feedback on our Iteration 0. These iterations focused on identifying the correct statistics to visualize, identifying the critical features to include, and ensuring the validity of such visualizations. We added \textit{detailed filters} that allow users to restrict their view to specific Boroughs, time periods, and categories, enabling the dashboard to support various use cases. Borough Forestry managers could examine the performance of their own jurisdictions, leadership could compare Boroughs, and external users could focus on the places or categories most relevant to them. 

We also worked with NYC Parks to identify a set of KPIs that are most important for decision-making. These KPIs are calculated automatically for the current displayed subset of data and are featured prominently at the top of the dashboard. This allows users to quickly access statistics aggregated at the level they are interested in.  

\paragraph{Feedback} The resulting ``Iteration 3'' dashboard (\Cref{fig:dashboard_iter3}) was close to its final functionality. However, NYC Parks feedback surfaced concerns that calculating KPIs only for the currently-selected slice of data sometimes made it harder rather than easier to make sense of the data. For example, if a Borough Forestry manager filtered to Manhattan, they would see Manhattan's performance in detail but lose the context needed to compare that performance to other Boroughs. This feedback pushed us toward a final design that retained important context and comparisons even while making the view more flexible. 

\subsubsection{Iterations 4-5 (refinement)}
\begin{figure}[!htbp]
    \centering
    \includegraphics[width=0.60\linewidth]{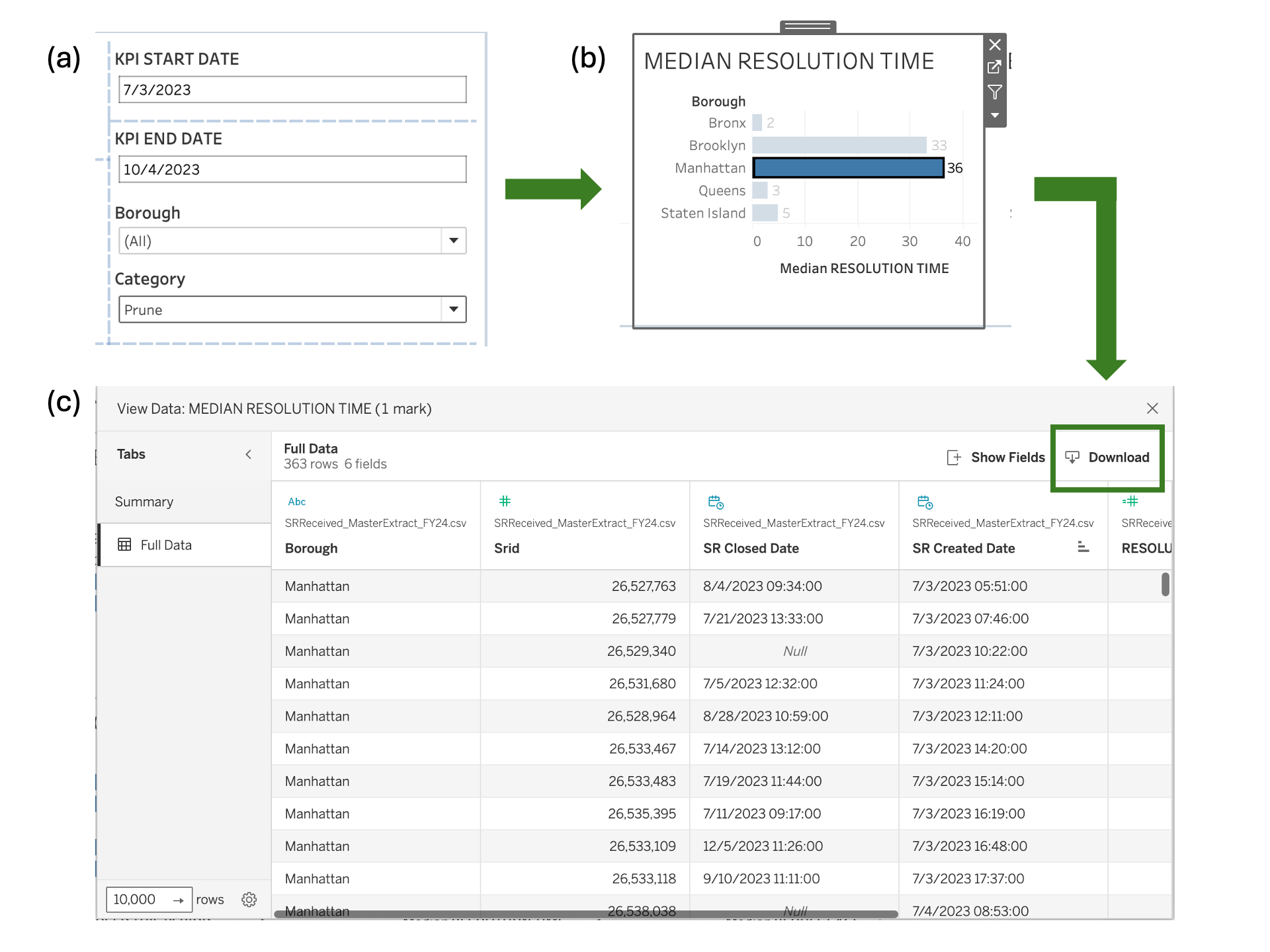}
    \caption{\textbf{(a)} Users can select any time frame, Borough, and SR Category to view Key Performance Indicators (KPIs) for. \textbf{(b)} Dashboard displays a set of KPIs (e.g., median resolution time for Prune SRs) for the selected data subset chosen in (a). \textbf{(c)} The dashboard further serves as a tool for data query. For example, a Borough Forestry manager who identifies inefficiencies based on the KPIs presented can easily access the full data used to calculate these KPIs and identify areas for improvement.}
    \label{fig:data_look}
\end{figure}

Our final iterations focused on making the dashboard more useful in practice, rather than adding entirely new kinds of analysis. 
One important refinement was to display top-line KPIs for \textit{all Boroughs} even when the user filters to a subset of the data. This preserves the ability to conduct focused exploration while maintaining cross-Borough context. Now, if a user filters for hazard requests in Manhattan, the top panel will display how well Manhattan is responding to Hazard incidents in the context of all other Boroughs' performance. 
A second refinement was the addition of \textit{data export capabilities}. After filtering to a subset of data, a user can select any statistics on the dashboard and export the raw data used to calculate those statistics. This feature, depicted in \Cref{fig:data_look}, makes the dashboard useful not only as a visualization tool but also as a lightweight query interface: if a user identifies a potential area of concern from the dashboard, they can quickly inspect the underlying cases without needing separate data-access workflows. The resulting dashboard is shown in \Cref{fig:dashboard_iter5}. 

\subsection{Outcome: Feedback, handoff, and non-adoption} 

\paragraph{Feedback} After the final iteration discussed above, the dashboard was shared with a wider range of stakeholders within NYC Parks, including the Commissioner’s Chief of Staff and Borough Forestry managers---the academic team (the lead undergraduate research intern, PhD student mentor, and faculty member) traveled in person to the NYC Parks offices to present the dashboard and elicit further feedback. We found eliciting feedback from different stakeholders in the same room to be extremely useful. For example, when we presented the way SRs are categorized on our dashboard, commissioner-level staff preferred for category labels to be consistent with labels visible to residents when they submit SRs, while Borough Forestry managers pushed back and preferred for labels to be consistent with the internal classification used for prioritization, which are more detailed. Surfacing these disagreements revealed that the choices were not interchangeable and there was no ``right'' answer; rather than simply needing further iteration, we had reached a fundamental tradeoff. This provided much-needed clarity about the implications of our design choices. 

The dashboard feedback was generally positive, but also uncovered certain concerns that had not surfaced in our conversations with a more limited set of stakeholders. For instance, some stakeholders expressed worries over the dashboard's potential to expose inefficiencies within their team's performance and how it may affect evaluations of individual teams. This revealed an interesting tension: the frequency of meeting and iteration that occurred between the NYC Parks Data System \& Analytics team and our academic team would likely have been slowed down substantially by involving such a wide range of stakeholders earlier on in the process, but prioritizing development efficiency and relying on one group of stakeholders, even when that group was intended to represent all user needs, meant that some perspectives were not represented as prominently as we carried out the iterative design process. 

\paragraph{Handoff} Next, we fully documented and transferred the codebase for the dashboard to the NYC Parks Data System \& Analytics team, so they could maintain, update, and incorporate the dashboard into their internal data infrastructure. This process included building a video walkthrough of the codebase and documentation to support future use and maintenance. 

\paragraph{Non-adoption} 
Despite the completion of this technical handoff, the dashboard was not ultimately used by the agency. One potential factor we identified was a change in the agency's operational structure shortly after the dashboard was transferred.

As discussed above, the dashboard was originally motivated by the need to make performance information more accessible to Borough Forestry managers, who at the time independently managed their own teams and geographic areas; this required them to inspect KPIs, compare outcomes, and explore underlying data. However, very shortly after the dashboard was transferred, NYC Parks began shifting toward a more centralized operational structure. Now all five Borough Forestry managers report to the Assistant Commissioner of Forestry---while they remain responsible for their own Boroughs, they share resources, staff, and equipment across Boroughs as needed. This change reduced the operational value of a tool designed to coordinate between decentralized teams.

This outcome illustrates how deployment depends not only on whether a tool is useful when designed, but also on whether the organizational workflows and structures continue to support its use. These sorts of changes can be difficult for academics to anticipate but also easy for agency partners to overlook in the midst of larger internal implications of the changes. Maintaining directed, frequent communication about next steps and expectations is crucial in order to situate an academic collaboration within an evolving agency's operations. At the same time, non-adoption should not overshadow other value produced during the development process itself: the project surfaced stakeholder preferences, generated operational and data-processing infrastructure, strengthened relationships between the academic and agency teams, and helped develop transferable technical expertise for the undergraduate developer (who now does very similar work for their job). 

\section{Key Frictions and Takeaways from Case Studies}
\label{sec:discussion}
We now distill four key frictions from our case studies and the collaboration in general. Each of Sections \ref{subsec:domain-knowledge}-\ref{subsec:organizational-changes} is centered around a main friction. While many of these challenges have been recognized in existing literature, we focus on illustrating the concrete ways we experienced and responded to them in our collaboration, along with the tradeoffs and limitations that remained, in hopes of helping other researchers anticipate and reason through similar situations in their own work. 

\subsection{Under-specified requirements and eliciting tacit domain knowledge}
\label{subsec:domain-knowledge}
In both projects, important requirements and desiderata were only surfaced once practitioners could react to concrete prototypes. In the tree-planting project, our initial optimization model satisfied the stated requirements but produced an operationally unrealistic schedule; feedback on candidate schedules revealed constraints that were implicit in the existing manual schedule but had not been articulated as formal requirements (e.g., annual planting capacity, accounting for the transition plan, alignment with prior public communication about phase assignments). Beyond revealing missing requirements, presenting stakeholders with multiple candidate solutions also helped them identify notable differences between solutions that our academic team would not have known were consequential, and generally refine preferences over trade-offs that had not previously been made explicit (e.g., how strongly to prioritize HVI 5 versus HVI 4 zones). In the dashboard project, stakeholders initially requested greater flexibility in filtering data, but their interactions with intermediate prototypes revealed that focusing on a filtered subset of the data could eliminate important comparative context, and that access to the underlying data was also an important unstated desideratum of the tool.

These experiences highlight how domain knowledge, including design requirements or preferences over design tradeoffs, is often not fully articulated in advance. Some requirements or context may seem so commonplace to practitioners that they do not articulate them until they encounter a solution that violates them, and some preferences may only become clear from comparing concrete alternatives. In both projects, we found it extremely useful to leverage prototypes to elicit tacit knowledge, refine operational preferences, and ultimately shape the problem formulation itself. These experiences underscore the importance of reserving sufficient time for iteration before deployment (which can often operate on an inflexible schedule), and of establishing development and communication processes that facilitate rapid feedback and revision. 

\subsection{Competing stakeholder priorities and decision authority}
Across the two case studies, we found that the process of formalizing the computational problem at hand often resulted in the academic team \textit{identifying} inconsistent or competing institutional priorities, while \textit{lacking the authority or expertise} to resolve them independently.
It became important to distinguish modeling and design decisions from choices requiring institutional judgment, especially when our face-time with collaborators was limited.

In particular, in the tree-planting project, implementing the requested time buffer made the optimization problem infeasible (since we were also required to visit each Community Board within each 3-year phase). To figure out how to resolve this, we presented our NYC Parks collaborators with analyses on which buffer lengths were feasible versus not, along with statistics and explicit examples of where the manual schedule violated either of the stated constraints. This allowed our collaborators to understand exactly where flexibility was needed and make informed decisions about how to approach relaxing the requirements. In the dashboard project, the tool was explicitly intended for distinct user groups, making tensions between competing priorities even more salient. Designing for multiple user groups and use cases raised questions about which comparisons should remain visible, which filters should be flexible, and how categories should be defined; observing explicit disagreement between stakeholders during the feedback interview helped clarify the distinction between cases where one interface could realistically serve multiple audiences versus when compromises were unavoidable.

Determining which requirements, and especially whose preferences, should inform decisions when they conflicted was difficult to navigate as an external research team. We found it important to establish a clear policy for making these judgment calls (in our case, deferring to the judgment of our NYC Parks Data System \& Analytics team collaborators). This approach still involved tradeoffs; relying on the NYC Parks Data System \& Analytics team to represent all needs of the dashboard enabled rapid development but also meant that some perspectives did not surface until much later in the process. Our experience illustrates the importance of identifying a consistent set of primary collaborators who can be trusted to resolve competing priorities that external researchers lack the authority to navigate, while emphasizing that reliance on a limited set of stakeholders can leave important perspectives unrepresented. 

\subsection{Data interoperability and bottlenecks}
Even with the NYC Open Data Law ensuring the availability of public data, the process of acquiring and preparing data in a format that was usable for a new analytical task became a notable bottleneck in our case studies. In the tree scheduling project, datasets needed for modeling and evaluation did not initially include the identifiers needed for direct linkage, and GIS files delineating zones were not promptly available to us. In the dashboard project, preparing for deployment required transitioning development from public data sources to NYC Parks' internal data infrastructure so the dashboard could be integrated into their internal system, which created additional overhead, even though the dashboard relied only on features that were publicly available. When possible, we reduced dependence on slow internal transfers by addressing data gaps in other ways: constructing crosswalks ourselves or using publicly available materials that were already close to the needed format. 

Managing expectations about data availability and finding ways to use the available data made the process more efficient. More proactively, we recommend early conversations not only about what data are available, but also about how quickly they can be shared, how they link across systems, and how they will be maintained within the operational environment. This also speaks to the importance of continuing to push for high-quality, public data. However, even if public data is sufficient and collaborators are not needed for data or technical execution, their expertise in interpreting the data and guiding \textit{what} is built is still crucial; as described in \Cref{subsec:domain-knowledge}, this is a nontrivial task. 

\subsection{Changes in agency priorities, structures, and personnel}
\label{subsec:organizational-changes}
Finally, we observed that development and handoff do not guarantee that a tool will be adopted. The dashboard project illustrates how tools designed to support certain agency workflows may become less useful when organizational structures and priorities change, either during or after the development of the tool. We kept this in mind while working on the tree scheduling project, trying to align our system design with the agency's future plans and to make our tool adaptable to objective or constraint changes that may arise as time passes; but such organizational changes can be difficult for external researchers to anticipate or may fundamentally alter the need for a tool.

To this end, we recommend that academics initiate frequent, upfront discussions about the agency's needs and vision for the tool once it is developed. 
Agency partners may be aware of upcoming organizational changes without immediately recognizing their implications for an external collaboration, making it useful for academic teams to proactively revisit assumptions about how a tool will fit into the agency's workflows. Such communication can help identify changing needs earlier and allow the project to adapt where feasible. For tools intended for handoff, it is also important to discuss ownership and maintenance responsibilities early, rather than treating them as end-of-project questions. 

However, we emphasize that technical readiness and sustained organizational use are distinct measures of success. While researchers can plan for tool flexibility, transferability, and clear maintenance responsibilities, they have limited control over changes in an agency's priorities, personnel, or workflows. Given the inherent unpredictability of deployment-focused projects, it is important to consider how academic team members can achieve their goals (e.g., skill development, methodological progress) even if a tool is ultimately not deployed.

\section{Conclusion}
In this paper, we provide a detailed account of a multi-year, academic-government collaboration with NYC Parks, centering on two case studies: an optimization model for scheduling tree planting that is planned for deployment, and a service request dashboard that was ultimately not deployed. We document the interactions, tradeoffs, successes, and failures of each project, and synthesize our experiences into four recurring frictions with practical lessons. 

While many of the challenges we encountered have been recognized in existing literature, we argue that documenting the specific context and reasoning behind our decisions, along with their eventual outcomes, makes these challenges more concrete and provides practical insights that other researchers can draw upon in their own collaborations. Importantly, this type of work is inherently context-dependent: there is rarely a single right approach to navigating challenges that arise, and as such, we do not present our experiences as a universal truth or best practices. Instead, we argue that detailed accounts of how researchers recognize, reason about, and respond to challenges in different settings can help other researchers make informed decisions when facing their own situations. As such, a richer literature documenting such experiences across diverse contexts is needed to develop a more practical understanding of what it takes to translate computational research into public-sector impact. By providing one such account, we hope to demonstrate the value of documenting these ``hidden methods'' and encourage a culture where their documentation is more commonplace.

Beyond the details and takeaways we have discussed so far, our experiences also speak to the inherent difficulties and unpredictability of deployment-focused work, no matter how prepared a research team is for the challenges. The needs, priorities, and organizational structures surrounding a project mean that researchers often have limited control over whether a tool is ultimately adopted or sustained in practice.
Given this uncertainty, we further emphasize that the value of designing deployable tools should not be measured only by whether a tool is fully institutionalized in its final form. As demonstrated in our case studies, the process of building towards deployment can nonetheless generate practical value by clarifying agency goals, surfacing hidden constraints, demonstrating what kinds of data products are useful, developing analytical insights or prototypes that inform future operational systems, and providing hands-on research and mentoring experience to students.  
Within academia, greater recognition of knowledge generated from the \textit{process} of developing and deploying public-sector tools can encourage researchers to pursue and document such work even though it is inherently risky, creating value even when projects do not achieve methodological novelty or sustained deployment. 
As advances in computational methods and data availability continue to create opportunities for public-sector impact, it is increasingly crucial that researchers are equipped not only with technical methods and evidence of successful deployments, but also a better understanding of the processes through which such collaborations are carried out. 

\begin{footnotesize}
\bibliographystyle{ACM-Reference-Format}
\bibliography{ref_cleaned}
\end{footnotesize}

\newpage
\appendix
\section{Public data and broader ecosystem} 
\label{app:data}
This collaboration was also enabled by a broader ecosystem of public data and civic infrastructure in New York City. In particular, the NYC Open Data Law \cite{nyc_open_data_law_2012} mandates that city agencies make their administrative data available to the public via a single portal, creating opportunities for both external research and internal tool-building. For many of our projects, this open administrative data was crucial: we started by working with fully public data, which are granular, updated regularly, and follow approximately the same data schema as the internal data \cite{nyc_design_commission_open_data, nycparks_forestry_service_requests, nycparks_forestry_risk_assessments, nycparks_forestry_inspections, nycparks_forestry_work_orders}. Logistically, this meant that there was no delay or friction in accessing the data, such as the need for data use agreements or non-disclosure agreements, which can often be a bottleneck in academic-government collaborations. It also meant that outside researchers could work with the same public data, and that versions of the tools based on public data could in theory be used by any member of the public, in addition to agency staff. 

Regardless, close collaboration with the agency was key for interpreting the data and understanding its limitations. For instance, some datasets in the Open Data portal are known to have inconsistencies or lack metadata, necessitating domain knowledge for resolution \cite{tussey2025principles}. Furthermore, as the two deployment-oriented projects progressed, we transitioned to using internal data so the tools could be more seamlessly integrated into the agency's existing workflows (and to access specific features and granularity that were not publicly available). This transition was relatively smooth, given that the internal data was similar to the public data, but still caused some delays and made clear the importance of public data.

More generally, a broader ecosystem surrounding open data, civic technology, and public interest research in NYC supports the collaboration in this paper. This ecosystem includes other city agencies (e.g., the Mayor's Office of Data Analytics (MODA), which supports other agencies in using data to support their work); NYC Open Data Week, an annual week-long event that brings together these various actors to share work and build connections; and many other researchers and city agencies who engage with the city's open data and each other. These all facilitate in-person and virtual connections between academic researchers and those outside academia, and provide a shared culture and infrastructure in using open data to support public interest work. One benefit we experienced from this is that, while this collaboration largely proceeded virtually, members of our academic and agency teams would often meet in person at such community events. 
\section{Full mixed-integer program for tree scheduling}
\label{appendix:trees}

As described in the main text, we make exceptions to certain constraints to ensure feasibility and alignment with operational goals. For clarity, we present the formulation without specifying these exceptions. \\

Data Given:
\begin{itemize}
    \item set of zones $Z$ (420 total)
    \item set of census tracts $T$ (2168 total)
    \item set of years $Y$ = $\{1, 2, 3, 4, 5, 6, 7, 8, 9\}$
    \item $HVI[t] \in \{1,2,3,4,5\}$ for each tract t in T 
    \item $\text{planting\_potential[z]}$ in each zone $z \in Z$
    \item $C$ = set of Community Boards (59 total)
\end{itemize}

Decision Variables: 

\begin{itemize}
    \item $x_{z,y}$:  a binary variable indicating whether zone $z$ is assigned to year $y$ 
    \item $p_{z,y}$: the number of trees planted in zone $z$ in year $y$
\end{itemize}

\subsection{Iteration 1}
Constraints:

\begin{enumerate}
    \item Each zone must be assigned to exactly one year in the cycle.
    \begin{equation*}
        \label{eq:assignment}
        \sum_{y \in Y} x_{z,y} = 1 \quad \forall z \in Z
    \end{equation*}

    \item Trees can only be planted in a zone during its assigned year, and the number of trees planted during that year cannot exceed the zone's estimated planting potential.

    \begin{equation}
        \label{eq:planting_link}
        p_{z,y} \leq \text{planting\_potential}[z] \cdot x_{z,y} 
        \quad \forall z \in Z, \forall y \in Y
    \end{equation}

    \item Visit at least one zone in each Community Board (CB) in each 3-year phase.
    \begin{equation*}
        \label{eq:cb_visit}
        \sum_{z \in Z_{c}} \sum_{y \in \text{block}(t)} x_{z,y} \geq 1 
        \quad \forall c \in C, \forall t \in \{1,4,7\}
    \end{equation*}
        where $\text{block}(t) := \{t, t+1, t+2\}$ represents each 3-year block, and $Z_{c} := $ the set of zones in Community Board $c$.

    \item Community Board Tree Capacity Constraint ($\leq$ 1300 trees per CB per year).
    \begin{equation*}
        \label{eq:cb_capacity}
        \sum_{z \in Z_{c}} p_{z,y} \leq 1300 
        \quad \forall c \in C, \forall y \in Y
    \end{equation*}

    \item Total Annual Tree Planting Capacity ($\leq$ 20,000 trees per year).
    \begin{equation*}
        \label{eq:annual_capacity}
        \sum_{z \in Z} p_{z,y} \leq 20000 
        \quad \forall y \in Y
    \end{equation*}

    \item Balancing Trees Planted Across Years: Limit total deviation of plantings between years to at most 10,000 trees.
    Define deviation variables $d_{y_1, y_2} \geq 0$ for each pair $(y_1, y_2)$:
    \begin{align*}
        \sum_{z \in Z} p_{z,y_1} - \sum_{z \in Z} p_{z,y_2} &\leq d_{y_1,y_2} \\
        \sum_{z \in Z} p_{z,y_2} - \sum_{z \in Z} p_{z,y_1} &\leq d_{y_1,y_2} \\
        \sum_{y_1 < y_2} d_{y_1,y_2} \leq 10000 
    \end{align*}
\end{enumerate}

Objective Function: Maximize Heat Vulnerability Index (HVI) Impact over Time. HVI scores were given at the census tract level, but since we create the schedule at the zone level, we used the average HVI of all census tracts in each zone $(\textit{Avg\_HVI})$ to capture its overall heat vulnerability. 
    \begin{align}
        \label{eq:objective}
        \text{Maximize } & \sum_{y \in Y} \sum_{z \in Z} 
        \textit{Avg\_HVI}[z] \cdot p_{z,y} \cdot \textit{time\_weight}[y] \\
        \text{where } & \textit{time\_weight}[y] = e^{-0.1 \cdot (y-1)}
    \end{align}

\subsection{Iteration 2}
New constraints:
\begin{itemize}
    \item No re-planting in transition plan zone for at least $k$ years. We instantiate $k=3$. With $\mathcal{T}_{2025}$ and $\mathcal{T}_{2026}$ as the sets of zones visited in 2025 and 2026, respectively, we prohibit re-planting in these zones during the following years:
    \begin{align*}
        \label{eq:transition_plan}
        &x_{i,y} = 0 
        \quad \forall i \in \mathcal{T}_{2025}, \; \forall y \in [k-2] \\
        &x_{i,y} = 0 
        \quad \forall i \in \mathcal{T}_{2026}, \; \forall y \in [k-1]
    \end{align*}

\end{itemize}

Revised objective function:

We use a nonlinear function $f(x) = x^2 / 5$ of each tract's HVI $x$ to strongly prioritize high-HVI areas first. We then take the product of each tract's weighted score $f(HVI[j])$ and its area to obtain its $\textit{Weighted\_HVI\_Tract}$:
$$ \textit{Weighted\_HVI\_Tract[j]} = f(HVI[j]) * \textit{Tract\_Area}[j]$$

Since zones are strict groupings of tracts, we can compute a normalized sum of the $\textit{Weighted\_HVI\_Tract}$ scores of all tracts j in each zone z to get $\textit{Weighted\_HVI\_Zone}$:
$$ \textit{Zone\_Priority\_Score}[z] = \frac{\sum_{\text{tract } j \text{ } \in z} \textit{Weighted\_HVI\_Tract}[j]}{\textit{Zone\_Area}[z]}  $$

Finally, the objective function becomes: 

$$ \sum_{z \in Z} \sum_{y \in Y} 
\textit{Zone\_Priority\_Score}[z] \cdot p_{z,y} \cdot \textit{time\_weight}[y]$$

\subsection{Iteration 3 (final)}
New constraints:
\begin{itemize}
    \item Each zone must be assigned to the same or an earlier phase than it was in the manual solution.
    \begin{align*}
        x_{z,y} = 0 
        \quad \forall z \in Z, \; \forall y > \text{last\_year\_in\_phase[$m_z$],}
    \end{align*}
     where $m_z$ is the year that zone $z$ was originally assigned to in the manual schedule, \\ last\_year\_in\_phase[$m$] = $3*\left\lceil \frac{m}{3} \right\rceil$ and the three phases are $P_1 = \{1, 2, 3\}, P_2 = \{4, 5, 6\}, P_3 = \{7, 8, 9\}$
\end{itemize}

\end{document}